\documentclass[twocolumn,aps,prb,nofootinbib,10pt]{revtex4-2}

\usepackage{graphicx}
\usepackage[dvipsnames]{xcolor}
\usepackage{bbm}
\definecolor{bdiv1-00}{HTML}{fcdc64}
\definecolor{bdiv1-01}{HTML}{f8955f}
\definecolor{bdiv1-02}{HTML}{d3583f}
\definecolor{bdiv1-03}{HTML}{9f2720}
\definecolor{bdiv1-04}{HTML}{541511}
\definecolor{bdiv1-05}{HTML}{020102}
\definecolor{bdiv1-06}{HTML}{332346}
\definecolor{bdiv1-07}{HTML}{634487}
\definecolor{bdiv1-08}{HTML}{7375be}
\definecolor{bdiv1-09}{HTML}{7bacef}
\definecolor{bdiv1-10}{HTML}{77edca}

\usepackage[
colorlinks=true,
linkcolor=bdiv1-07,
citecolor=bdiv1-07,
urlcolor=bdiv1-07,
]{hyperref}

\usepackage{stix}
\usepackage{xspace}
\usepackage{amsmath}
\usepackage{amsfonts}
\usepackage{amssymb}
\usepackage{mathtools}
\usepackage{braket}
\usepackage{comment}
\usepackage[capitalize]{cleveref}
\usepackage{sidecap}
\usepackage{chemformula}
\usepackage{enumitem}

\usepackage{makerobust}
\newcommand{\makeauthor}[2]{\newcommand{#1}[1]{{%
  \protect%
  \color{#2}{%
    \bfseries%
    \begingroup\escapechar=-1\edef\x{\endgroup\string#1}\x:%
  }\itshape{} ##1}}%
  \MakeRobustCommand#1}

\makeatletter
\let\supp@orig@hangfrom@section\@hangfrom@section
\newcommand{\supplement}[1]{%
  \onecolumngrid%
  \clearpage%
  \title{#1}%
  \maketitle%
  \onecolumngrid%
  \let\@hangfrom@section\supp@orig@hangfrom@section%
  \let\@sectioncntformat\relax%
  \def\theequation@prefix{}%
  \let\cref@section@alias\relax%
  \let\cref@subsection@alias\relax%
  \let\cref@subsubsection@alias\relax%
  \crefalias{appendix}{section}%
  \crefalias{subappendix}{subsection}%
  \crefalias{subsubappendix}{subsubsection}%
  \setcounter{section}{0}%
  \setcounter{subsection}{0}%
  \setcounter{subsubsection}{0}%
  \setcounter{equation}{0}%
  \setcounter{figure}{0}%
  \setcounter{table}{0}%
  \setcounter{page}{1}%
  \renewcommand{\thesection}{S\arabic{section}}%
  \renewcommand{\thesubsection}{\Alph{subsection}}%
  \renewcommand{\thesubsubsection}{\arabic{subsubsection}}%
  \renewcommand{\theequation}{S\arabic{equation}}%
  \renewcommand{\thefigure}{S\arabic{figure}}%
  \renewcommand{\thetable}{S\Roman{table}}%
  \renewcommand{\thepage}{S\arabic{page}}%
  \numberwithin{figure}{section}%
  \numberwithin{table}{section}%
  \numberwithin{equation}{section}%
  \renewcommand{\theHsection}{S\arabic{section}}%
  \renewcommand{\theHsubsection}{\theHsection.\arabic{subsection}}%
  \renewcommand{\theHsubsubsection}{\theHsubsection.\arabic{subsubsection}}%
  \renewcommand{\theHequation}{\theHsection.\arabic{equation}}%
  \renewcommand{\theHfigure}{\theHsection.\arabic{figure}}%
  \renewcommand{\theHtable}{\theHsection.\arabic{table}}%
}
\makeatother
\makeatletter
\def\maketitle{
\@author@finish
\title@column\titleblock@produce
\suppressfloats[t]}
\makeatother

\let\oldcite\cite
\renewcommand{\cite}[1]{\if\relax\detokenize{#1}\relax\textbf{\color{red}[?]}\else\oldcite{#1}\fi}

\newcommand{\vdagger}{\vphantom{\dagger}}
\newcommand{\bv}[1]{\boldsymbol{#1}}

\newcommand{\Tr}{\mathrm{Tr}}

\def\rtwo{\sqrt{\smash{2}\vphantom{-}}}

\def\AFD{%
  \ifmmode%
    \mathrm{\overline{FD}}%
  \else%
    $\mathrm{\overline{FD}}$\xspace%
  \fi%
}

\makeauthor{\lk}{bdiv1-02}

\def\paperAuthors{%
    \author{Lennart~Klebl}
    \email{lennart.klebl@uni-wuerzburg.de}
    \affiliation{Institut für Theoretische Physik und Astrophysik and Würzburg-Dresden Cluster of Excellence ctd.qmat, Universität Würzburg, 97074 Würzburg, Germany}
    }
\def\paperTitle{%
  Quantum Paraelectricity in \ch{SrTiO3} from the Electron--Phonon
  Functional Renormalization Group
}

\begin{document}

\title{\paperTitle}
\paperAuthors

\date{\today}

\begin{abstract}
  \ch{SrTiO3} is the archetypal quantum paraelectric: its polar phonon softens
  on cooling, yet the ferroelectric transition never occurs. This is commonly
  attributed to quantum fluctuations of the lattice, while the role of the
  electrons has remained unclear. We address this question with the recently
  developed \emph{ab initio} electron--phonon functional renormalization group
  [EPFRG; \href{https://doi.org/10.1103/mvyv-cp9d}{PRB~(2026)}], which
  treats electron--electron and electron--phonon interactions from a unified
  perspective. The phonons are renormalized by all electronic fluctuation
  channels, which generates phonon self-energies as well as anharmonic effects,
  i.e., the part of the electronic vertex that cannot be represented by phonon
  exchange.
  Starting from first principles, the EPFRG finds the antiferrodistortive
  instability at the $R$ point. Once this instability is suppressed, the random
  phase approximation predicts a ferroelectric ground state, whereas in the
  EPFRG the polar phonons remain stable. Resolving the flow by fluctuation
  channel shows that pair and spin fluctuations counteract the ferroelectric
  tendency: the former act on energy scales between the electronic bandwidth and
  the band gap, the latter only once the flow reaches energies inside the gap.
  Electronic correlations thus help stabilize the quantum paraelectric ground
  state of \ch{SrTiO3}.
\end{abstract}

\maketitle

\section{Introduction}%
Strontium titanate (\ch{SrTiO3}) is a cubic perovskite close to a
ferroelectric (FE) instability. Its static dielectric constant increases to
values of order $10^4$ upon cooling and saturates below
$\sim4\,\mathrm{K}$~\cite{muller1979srtio3}, which identifies \ch{SrTiO3} as a
quantum paraelectric (QPE). Microscopically, the zone-center polar
transverse-optical mode softens continuously with lowered
temperature~\cite{cowley1964lattice}, but it never condenses. At
$T\approx105\,\mathrm{K}$, well above the saturation temperature of the FE mode,
the bulk crystal undergoes a non-polar transition, where the octahedral-rotation
mode at the $R$ point freezes in. This so-called antiferrodistortive (\AFD) mode
staggers the rotations of neighboring \ch{TiO6} octahedra and lowers the
symmetry from cubic to tetragonal~\cite{unoki1967electron, fleury1968soft,
shirane1969latticedynamical}. The proximity to the FE phase can be seen from how
little it takes to stabilize it: exchanging \ch{^{16}O} for
\ch{^{18}O}~\cite{itoh1999ferroelectricity}, substituting a few percent of
\ch{Sr} by \ch{Ca}~\cite{bednorz1984sr1xcaxtio3}, or applying epitaxial
strain~\cite{haeni2004roomtemperature} all suffice, and pristine \ch{SrTiO3} is
accordingly regarded as being close to a FE quantum critical
point~\cite{rowley2014ferroelectric}. In the established picture the zero-point
motion of the ions is responsible for preventing polar
order~\cite{muller1979srtio3, zhong1996effect}, with the interplay between the
\AFD and FE lattice instabilities as a further ingredient~\cite{zhong1996effect,
aschauer2014competition}.

Much of the rich phenomenology of \ch{SrTiO3} can be traced back to this incipient
ferroelectricity. Intense terahertz (THz) pulses resonant with the soft polar
mode transiently induce FE order~\cite{li2019terahertz, nova2019metastable} and
drive pronounced nonlinear lattice dynamics~\cite{kozina2019terahertzdriven,
fechner2024quenched}. When driven circularly, the polar phonons acquire angular
momentum and give rise to giant transient (pseudo-) magnetic fields---so-called
dynamical multiferroicity~\cite{juraschek2017dynamical, basini2024terahertz,
klebl2025ultrafast}. Upon lifting the cubic symmetry of the bulk, polarization
appears spontaneously: thin films, both strained and strain-free, are
ferroelectric~\cite{haeni2004roomtemperature, jang2010ferroelectricity}, the
twin walls separating tetragonal \AFD domains are polar~\cite{scott2012domain,
salje2013domains, frenkel2017imaging}, and the domain pattern of the substrate
shapes the transport through \ch{LaAlO3}/\ch{SrTiO3} (LAO/STO)
interfaces~\cite{honig2013local, kalisky2013locally, frenkel2017imaging}.
Superconductivity sets in upon electron doping at remarkably dilute carrier
concentrations~\cite{schooley1964superconductivity, lin2014critical,
allen2013conductionband, collignon2019metallicity}. As the Fermi energy in this
regime is smaller than the energies of the relevant phonons, the adiabatic
assumptions underlying Migdal--Eliashberg theory break
down~\cite{gorkov2016phonon, gastiasoro2020superconductivity}. The
superconducting dome lies close to the FE quantum critical point, and $T_c$
responds to isotope substitution, \ch{Ca} doping, and
strain~\cite{stucky2016isotope, rischau2017ferroelectric, ahadi2019enhancing}.
This has motivated scenarios in which the soft FE modes mediate pairing,
coupling to the electrons either linearly (which requires spin--orbit
coupling)~\cite{kozii2019superconductivity, yu2022theory,
gastiasoro2023generalized}, or quadratically~\cite{volkov2022superconductivity,
santacesaria2026twophonon}; see Refs.~\cite{edge2015quantum,
gastiasoro2020superconductivity} for further proposals. Related questions
concern the two-dimensional superconductivity of the LAO/STO
interface~\cite{reyren2007superconducting, caviglia2008electric}.

\begin{figure*}
    \centering
    \includegraphics{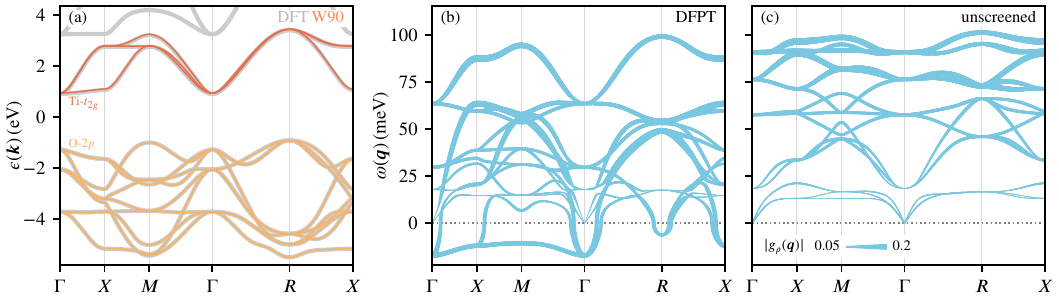}
    \caption{
      Electronic bands~(a), fully screened unstable phonon bands from DFPT~(b),
      and unscreened, stable phonon band structure~(c) of \ch{SrTiO3}. Removing
      the electronically mediated contributions of the \ch{O}-$2p$ (red) and
      \ch{Ti}-$t_{2g}$ sectors (orange, both maximally localized
      Wannierizations) to the phonon dispersion~(b) recovers a stable phonon
      band structure~(c). We indicate the normalized electron--phonon coupling
      $g_\rho(\bv q)$ of each phonon mode $\rho$ as line thickness in
      panels~(b,c).
    }
    \label{fig:model}
\end{figure*}

A first-principles description of the QPE ground state is far from
straightforward. Within the harmonic approximation, density functional
perturbation theory (DFPT)~\cite{baroni2001phonons} predicts an instability
through imaginary frequencies for both the FE and the \AFD modes [cf.\
\cref{fig:model}(b)]. Capturing the QPE instead requires methods that are
capable of treating anharmonicity and the quantum nature of the ions, such as
effective Hamiltonians parametrized from first
principles~\cite{zhong1996effect}, quantum-mechanical descriptions of the ionic
motion~\cite{esswein2022ferroelectric}, or simulations with machine-learned
interatomic potentials~\cite{he2022structural, verdi2023quantum}. Only recently,
a first-principles-based effective theory of the coupled FE and \AFD modes that
reproduces the QPE phase has become available~\cite{shin2021quantum,
latini2021ferroelectric}. The above approaches all have in common that electrons
appear only implicitly as the Born--Oppenheimer energy surface which the ions
move on. They hence do not specify the electronic processes generating the
effective, anharmonic interactions among the lattice modes.

We here take the perspective of describing the absence of ferroelectricity in
\ch{SrTiO3} from the electronic side, motivated by two observations. First, the
lattice instabilities of \ch{SrTiO3} can be traced to electronic interband
processes: When the electronically mediated contribution is removed from the
DFPT force constants~\cite{berges2023phonon, schobert2024initio}, all phonon
branches are stable [\cref{fig:model}(c)]. Second, \ch{SrTiO3} is a band
insulator. The gap suppresses low-energy electronic fluctuations, such that a
weak-coupling treatment of the electronic interactions is expected to be
controlled. To resum electronically mediated contributions in an unbiased way,
we use the electron--phonon functional renormalization group
(EPFRG)~\cite{baum2026electron}, which extends the
FRG~\cite{metzner2012functional, platt2013functional, dupuis2021nonperturbative}
in its truncated-unity form (TUFRG)~\cite{husemann2009efficient,
lichtenstein2017highperformance, profe2024diverge} by phonon-mediated
interactions, building on earlier FRG studies of electron--phonon
models~\cite{wang2015phonon, yang2022functional, yang2024charge}.

The paper is structured as follows: In \cref{sec:model}, we introduce the
\emph{ab initio} model of \ch{SrTiO3}, the unscreening of the DFPT phonons, and
the EPFRG, including the decomposition of the flowing vertex into phonon
self-energies and the remaining, non-phonon-mediated interactions.
\Cref{sec:results} presents the scale-dependent phonon dispersions: we first
discuss the \AFD instability, then suppress the \AFD modes to study the polar
sector, and finally resolve the renormalization of the FE modes by fluctuation
channel and energy scale. We summarize and discuss open questions in
\cref{sec:conclusions}.

\section{Model \& Method}%
\label{sec:model}
The electronic structure of \ch{SrTiO3} is obtained from density functional
theory (DFT). We plot the DFT band structure in \cref{fig:model}(a), along with
the twelve Wannierized~\cite{marzari2012maximally} \ch{O}-$2p$ and
\ch{Ti}-$t_{2g}$ bands. To get the phonon band structure and electron--phonon
coupling (EPC) in the Wannier basis, we perform DFPT
simulations~\cite{baroni2001phonons, giustino2007electron}, resulting in the
unstable phonon band structure shown in \cref{fig:model}(b). We calculate
electron--electron interactions in the twelve-band (Wannier) model using the
constrained random phase approximation
(cRPA)~\cite{aryasetiawan2004frequencydependent} as implemented in
\textsc{RESPACK}~\cite{nakamura2021respack, kurita2023interface}. Details on the
first-principles simulations are given in \cref{app:abinitio}. To treat the
phonon instabilities of \ch{SrTiO3} in a controlled manner, we unscreen the
electronic contribution to the phonon band structure~\cite{berges2023phonon,
schobert2024initio}. To good approximation, this amounts to the following
decomposition of the DFPT dynamical matrix $C_\mathrm{DFPT}(\bv q)$:
\begin{equation}
  C_\mathrm{DFPT}(\bv q) = C(\bv q) + \Pi_\mathrm{unscr}(\bv q) \approx C(\bv q) +
  2g(\bv q) \chi^0(\bv q) g^\dagger(\bv q)\,,
  \label{eq:unscr}
\end{equation}
with $g(\bv q)$ the EPC and $\chi^0(\bv q)$ the free electronic particle--hole
susceptibility of the twelve-band model, where we suppress electronic indices for
clarity. The unscreened phonon band structure shown in \cref{fig:model}(c) is
obtained from diagonalizing $C(\bv q)$, i.e., subtracting the electronically
mediated phonon renormalization. Note that the unscreening has the desired
effect of hardening the unstable modes. This already hints at the fact that
phonon instabilities in \ch{SrTiO3} can be partially understood from
\emph{electronic} interband processes, because these are the only nonzero
elements of $\chi^0(\bv q)$ in the undoped case.

We address ordering tendencies by employing the recently developed
electron--phonon functional renormalization group
(EPFRG)~\cite{baum2026electron}. It is based on the exact reformulation of
harmonic phonon modes\footnote{%
  The unscreened phonon model is expected to be considerably more harmonic than the full
  DFPT phonons, because much of the low-energy anharmonicity is
  \emph{electronically} generated---precisely the effect we aim to include in
  the EPFRG treatment.
} as retarded electronic interactions:
\begin{equation}
  \label{eq:ep-vertex}
  V^\mathrm{ph}(\bv q,\nu) = g^\dagger(\bv q) D(\bv q,\nu) g(\bv q)\,.
\end{equation}
Here, $D(\bv q,\nu) = -(C(\bv q)+\nu^2)^{-1}$ is the unscreened phonon
propagator and $\nu$ a bosonic Matsubara frequency. The EPC $g(\bv q)$ gives the
induced interaction nontrivial structure in the electronic sector, most
prominently on interorbital \ch{Ti}-$t_{2g}$/\ch{O}-$2p$ bonds. The EPFRG tracks
the evolution of the \emph{electronic} two-particle interaction as a function of
a regulator $\Lambda$ from the ultraviolet (UV, $\Lambda=\infty$) to the
infrared (IR, $\Lambda=0$), including both the Coulomb tensor obtained from cRPA
and the phonon-induced vertex \cref{eq:ep-vertex}. In order to make the EPFRG
flow numerically tractable, we employ the following standard approximations:
We treat vertices statically, use a sharp Matsubara frequency cutoff, set the
temperature to zero ($T=0$), and discard electronic self-energy effects (see
\cref{app:frg-details}). The occurrence of an ordered phase is then signaled as
a divergent two-particle interaction at a critical scale $\Lambda_c$,
which---under the approximations taken---roughly corresponds to a critical
temperature. Restricting the EPFRG to the charge (direct particle--hole) channel
recovers the RPA~\cite{fischer2024spin}. In the phonon picture, this is
equivalent to standard electronically mediated phonon
renormalization~\cite{baum2026electron}. Note that the unstable phonon band
structure in \cref{fig:model}(b) would be reproduced exactly when integrating
the RPA series to $\Lambda=0$.

To understand the phonon band structure as a function of the RG scale $\Lambda$,
i.e., the renormalized phonon band structure, we split the electronic
two-particle interaction $V^\Lambda$ into two parts: One that is representable
by a phonon self-energy $\Pi^\Lambda$ and the rest. We build the projector
\begin{equation}
  P_\mathrm{ph} = g^\dagger\,\frac{\mathcal G}{\mathcal G^2 + \eta_T^2} \,,
  \qquad \mathcal G = gg^\dagger \,,
\end{equation}
with $\mathcal G$ a square matrix in atomic sites/directions and $g$ the
rectangular EPC matrix in atomic sites/directions and electronic bilinears, for
every density-density transfer momentum $\bv q$. The Tikhonov regularization
parameter $\eta_T$ is necessary to consistently include acoustic and dispersive
phonon bands, where for the acoustic modes $g_\rho(\bv q=0)=0$. We choose
$\eta_T$ as $1\,\%$ of the maximum eigenvalue of $\mathcal G$ across all $\bv
q$. The electronic two-particle interaction that is (not) representable as
phonon self-energy, $X^\Lambda_\mathrm{ph}$ ($V^{\Lambda, \perp}$), can then be
obtained through
\begin{equation}
\begin{aligned}
  V^\Lambda &{}= V^{\infty} + g^\dagger X_\mathrm{ph}^\Lambda g + V^{\Lambda, \perp} \,, \\
  X_\mathrm{ph}^\Lambda &{}= P_\mathrm{ph}^\dagger \big(V^\Lambda -
  V^\infty\big) P_\mathrm{ph} \,,
\end{aligned}
  \label{eq:split}
\end{equation}
where $V^\infty$ is the bare vertex in the UV, i.e., the cRPA Coulomb repulsion
plus the phonon-mediated interaction \cref{eq:ep-vertex} at $\nu=0$. The representable
part, $X^\Lambda_\mathrm{ph}$, is translated to a phononic self-energy
$\Pi^\Lambda$ by inverting the phonon Dyson equation:
\begin{equation}
  D^\Lambda(\bv q) = D(\bv q,0) + X^\Lambda_\mathrm{ph}(\bv q)
  = \big[D^{-1}(\bv q,0) - \Pi^\Lambda(\bv q)\big]^{-1} \,,
  \label{eq:dyson}
\end{equation}
i.e., $\Pi^\Lambda = D^{-1} - (D + X^\Lambda_\mathrm{ph})^{-1}$
evaluated at $\nu=0$. The renormalized phonon band structure at scale $\Lambda$
then follows from diagonalizing $C^\Lambda(\bv q) = C(\bv q) + \Pi^\Lambda(\bv
q)$. Since the orthogonal part $V^{\Lambda,\perp}$ is \emph{not} representable
in the phonon basis, it corresponds to anharmonic terms beyond self-energy
effects in a purely phononic picture.

\begin{figure}
  \centering
  \includegraphics{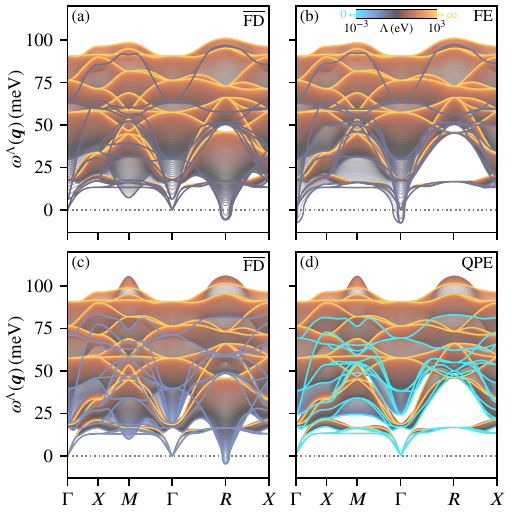}
  \caption{
    Flowing phonon band structure in EPFRG. Panels~(a,b) display the traditional
    result obtained from phonon renormalization (i.e., random phase
    approximation), while panels~(c,d) incorporate all interaction channels
    in the EPFRG. All panels share the color scale given in~(b). The
    left column~(a,c) demonstrates that \ch{SrTiO3} is unstable towards the
    antiferrodistortive (\AFD, $\bv q=R$) phase in both EPFRG~(c) and RPA~(a).
    Projecting out the \AFD modes [see \cref{eq:afd-projector}] yields a
    ferroelectric (FE, $\bv q=0$) instability in RPA~(b), while EPFRG results in
    stable phonon bands down to zero energy $\Lambda\to0$, i.e., a quantum
    paraelectric state (QPE, d).
  }
  \label{fig:flowph}
\end{figure}

\section{Results}%
\label{sec:results}
We show the scale-dependent phonon band structures in \cref{fig:flowph}.
Panel~(a) represents the standard RPA phonon renormalization result (i.e.,
restricting the EPFRG to the direct particle--hole channel), while panel~(c)
incorporates all electronic fluctuation channels (full EPFRG). We observe that
in both cases, the system develops an instability towards an antiferrodistortive
(\AFD) state~\cite{unoki1967electron, fleury1968soft,
shirane1969latticedynamical}. This is identified by the phonon mode that becomes
imaginary at wave vector $\bv q=R$ and by its displacement
eigenvector~\cite{cowley1964lattice, shirane1969latticedynamical}. Comparing the
critical scale of the RPA~(a) and the EPFRG~(c) result, we observe that the
incorporation of pair, magnetic, and vertex correction channels in the EPFRG
results in a drastically reduced value: $\Lambda_c^{\AFD} \approx
0.64\,\mathrm{eV}$ (RPA) vs.~$\Lambda_c^{\AFD} \approx 0.27\,\mathrm{eV}$
(EPFRG).\footnote{
  Since the EPFRG flow has to be terminated before the two-particle vertex
  diverges, we extrapolate the last steps of the phonon self-energy
  $\Pi^\Lambda$ such that the modes in \cref{fig:flowph} actually reach zero
  frequency and become imaginary.
}
% ==> FDB_D_flow.dat <==
% 6.41967e-01 0.00000e+00 0.00000e+00 8.05839e+01 4.12102e+00
% ==> FDB_flow.dat <==
% 2.65387e-01 5.19060e+00 7.19612e+00 8.00531e+01 6.37721e+00

The \AFD instability prevents the flow from reaching $\Lambda\to0$ and
consequently the study of the FE/QPE phases, because it results in a divergent
electronic two-particle vertex at nonzero $\Lambda_c$. The corresponding state
requires a $\rtwo\times\rtwo\times2$ supercell~\cite{unoki1967electron,
shirane1969latticedynamical, glazer1972classification,
howard1998grouptheoretical}, which is numerically extremely costly to treat in
the EPFRG framework.\footnote{%
  The $4\times$ enlargement of the unit cell increases the cost of evaluating
  the fermionic loops, which scales as $\mathcal O(n_\mathrm{orb}^2)$, by
  \emph{at least} a factor of 16; the interchannel projections and diagram
  evaluations scale even worse, as $\mathcal O(n_\mathrm{orb}^3)$ and
  $\mathcal O(n_\mathrm{orb}^2 n_\mathrm{ff})$,
  cf.~Ref.~\cite{baum2026electron}.
} To circumvent this issue, we
instead construct a minimal local damping operator $P_\AFD(\bv q)$ of the \AFD
modes as follows:
\begin{equation}
  P_\AFD(\bv q) = \frac12\sum_{n=x,y,z} \tau_n^{\vdagger}(\bv q)\,\tau_n^\dagger(\bv q) \,.
  \label{eq:afd-projector}
\end{equation}
The vectors $\tau_n(\bv q)$ are the Bloch sums of the rigid rotation of a
\ch{TiO6} octahedron about the axis $\hat n$. $P_\AFD$ is therefore fixed by
geometry alone. It is Hermitian, $O_h$-covariant, strictly local, and satisfies
$0\le P_\AFD\le1$. Away from $R$, $P_\AFD$ is not idempotent ($P_\AFD^2\neq
P_\AFD^{\vphantom{2}}$); normalizing it per $\bv q$ would make it discontinuous
on the $\Gamma$--$X$ lines. This cannot be improved upon; \cref{app:symmetry} shows
with the theory of band representations~\cite{bradlyn2017topological,
cano2018building, elcoro2017double} that every continuous, $O_h$-covariant
operator that singles out the three \AFD branches must give up idempotency.

\begin{figure}
  \includegraphics{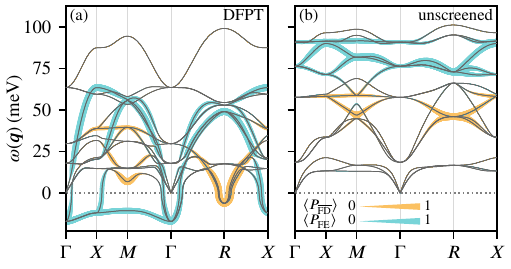}
  \caption{
    Projection operators onto the \AFD and FE phonon sectors. Fully screened
    (DFPT)~(a) and unscreened~(b) phonon bands with line widths proportional to
    the \AFD (FE) weight $\braket{P_\AFD}$ ($\braket{P_\mathrm{FE}}$) of each
    mode in orange (blue). Both operators are constructed by symmetry and
    geometry alone, yet they single out the unstable \AFD (FE) branch at $R$
    ($\Gamma$) of the DFPT phonons~(a).
  }
  \label{fig:proj}
\end{figure}

Incorporating the local form \cref{eq:afd-projector} of the \AFD states as damping
into the phonon propagator results in
\begin{equation}
  D(\bv q,\nu) = \mathrm{Herm}\Big[-\big(\omega^2(\bv q) + \nu^2 -
  i \eta_\AFD P_\AFD(\bv q)\big)^{-1}\Big] \,,
  \label{eq:damping}
\end{equation}
where we set $\eta_\AFD = 5\cdot10^{-3}\,\mathrm{eV}^2$, $\mathrm{Herm}[A]=(A+A^\dagger)/2$
denotes the Hermitian part, and $\omega^2(\bv q)$ is the diagonal matrix of
eigenvalues of $C(\bv q)$. We work in the
eigenbasis of $C(\bv q)$, into which we rotate $P_\AFD$ from the Cartesian
basis. A mode with $P_\AFD$ eigenvalue $\lambda_\AFD$ is thus damped with
$\eta_\AFD\lambda_\AFD$. To confirm that the damping operator actually matches the
\AFD states, we compute the overlap $\braket{\rho|P_\AFD(\bv q)|\rho}$ with each
of the phonon modes in \cref{fig:proj} (in orange). In the unstable DFPT phonon
band structure~(a), we clearly observe that it overlaps mostly with the
imaginary mode at $\bv q=R$. Panel~(b) presents the overlap in the
\emph{unscreened} phonon band structure, which allows us to identify the \AFD
modes as the second set of bands at $\bv q=R$.

Using the damped phonon propagator of \cref{eq:damping} in the EPFRG flow, we
find that it fulfills its purpose of suppressing the $\bv q=R$ instability.
\Cref{fig:flowph}(b) shows the RPA result, which reveals the expected FE
instability ($\bv q=\Gamma$). The critical scale is slightly reduced to
$\Lambda_c^\mathrm{FE}\approx0.40\,\mathrm{eV}$ (compared to the \AFD scale
$\Lambda_c^\AFD\approx0.64\,\mathrm{eV}$). Interestingly, the full EPFRG
no longer shows a divergence [cf.~\cref{fig:flowph}(d)] and the phonons
consequently remain stable down to $\Lambda=0$---the quantum paraelectric state.
This means that the EPFRG description (i)~correctly identifies the \AFD phonon
instability at intermediate scales, and (ii)~does not produce an FE instability once
this mode is suppressed in the phonon propagator $D$ [and in the induced
$V^\mathrm{ph}$, cf.~\cref{eq:ep-vertex}], in contrast to the RPA.
% ==> FE_D_flow.dat <==
% 4.02413e-01 0.00000e+00 0.00000e+00 8.11008e+01 3.23322e+00
% ==> FE_flow.dat <==
% 4.53086e-07 4.39346e+00 5.92993e+00 6.56338e+01 6.72030e+00

To understand the diagrammatic processes that result in the suppression of the FE
instability, we resolve which stages of the flow feed into the FE sector. To
this end, we construct an FE projector $P_\mathrm{FE}$ in analogy to $P_\AFD$:
The three $T_{1u}$ Slater patterns, which displace the \ch{Ti} atoms along each
of the Cartesian directions against their six \ch{O} neighbors (mass-weighted),
define the polar displacements by symmetry and geometry alone. The overlap of
the projector constructed in this way, $P_\mathrm{FE}$, with the (unscreened)
phonon band structures is shown in \cref{fig:proj}(a,b) in blue, demonstrating
that it singles out the correct modes. In the EPFRG, however, the FE tendency is
encoded in the \emph{electronic} two-particle vertex. We therefore translate
$P_\mathrm{FE}$ to the electronic sector through the EPC, in the same way as
phonons are translated into the phonon-mediated interaction, see
\cref{eq:ep-vertex}. With $S_\mathrm{FE}$ the matrix whose columns are the three
$T_{1u}$ Slater patterns, expressed in the space of phonon displacements, the
columns of $G_\mathrm{FE}=g^\dagger S_\mathrm{FE}$ are the electronic bilinears
that couple to the FE displacements, and
\begin{equation}
  \tilde P_\mathrm{FE} = G_\mathrm{FE}^{\vdagger}\big(G_\mathrm{FE}^\dagger
    G_\mathrm{FE}^{\vdagger}\big)^{-1}G_\mathrm{FE}^\dagger
  \label{eq:pfe}
\end{equation}
projects onto the electronic subspace that couples to the FE phonons (at $\bv
q=0$). Projecting an electronic vertex $V$ onto this subspace yields $\tilde
P_\mathrm{FE} V \tilde P_\mathrm{FE} = G_\mathrm{FE}^{\vdagger} \,
M_\mathrm{FE}^{\vdagger}(V)\,G_\mathrm{FE}^\dagger$, with
\begin{equation}
  M_\mathrm{FE}^{\vdagger}(V) = \big(G_\mathrm{FE}^\dagger
  G_\mathrm{FE}^{\vdagger}\big)^{-1} G_\mathrm{FE}^\dagger V
  G_\mathrm{FE}^{\vdagger}\big(G_\mathrm{FE}^\dagger
  G_\mathrm{FE}^{\vdagger}\big)^{-1} \,,
  \label{eq:pfe-m}
\end{equation}
which is a matrix in the space of the three $T_{1u}$ Slater patterns. Note that
$O_h$ symmetry renders $M_\mathrm{FE}$ proportional to the identity, which
serves as a valuable cross-check and means that the action of $V$ on the FE
sector is characterized by a single number.

\begin{figure}
  \includegraphics{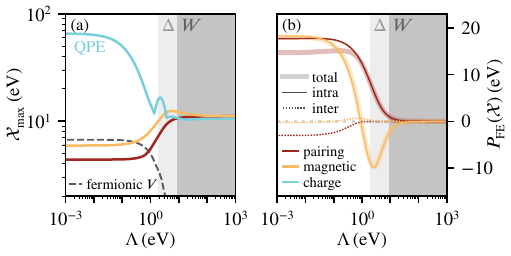}
  \caption{
    EPFRG flow into the quantum paraelectric (QPE) phase, with the \AFD modes
    damped through \cref{eq:afd-projector}. Panel~(a) displays the leading
    eigenvalues of the pairing, magnetic, and charge channels as a function of
    the RG scale $\Lambda$ as well as the largest element of the
    non-phonon-mediated vertex $\max|V^{\Lambda,\perp}|$ (``fermionic $V$'',
    dashed). The non-RPA contributions to the ferroelectric (FE) mode are shown
    in panel~(b), split by their origin channel (pairing, magnetic) and
    mediating loop (intraband solid, interband dotted, total thick). The
    background is shaded by energy scales: $W$ the overall bandwidth of the
    electronic system, and $\Delta$ its gap. At scales inside the gap, both the
    pair (red) and the spin (yellow) contributions are
    \emph{repulsive} to the FE mode, eventually suppressing its divergence at
    smaller $\Lambda$.
  }
  \label{fig:flow}
\end{figure}

To resolve which diagrams act on the FE sector, we apply \cref{eq:pfe-m}
separately to each diagrammatic channel $\mathcal X$ that feeds into the charge
channel $V^\mathrm{ch} = 2V^\mathcal{D} - V^\mathcal{C}$, where the TUFRG
projection of the full vertex $V$ to channel $\mathcal Y$ is defined as
\begin{equation}
  V^\mathcal{Y} =
  \!\!\!\!\!\! \sum_{\mathcal X\in\{\mathcal P,\mathcal C,\mathcal D\}} \!\!\!\!\!\!
    V^\mathcal{Y[X]} =
  \!\!\!\!\!\! \sum_{\mathcal X\in\{\mathcal P,\mathcal C,\mathcal D\}} \!\!\!\!\!\!
    \mathbb Y[\mathbb X^{-1}[\mathcal X]] \,.
\end{equation}
Since the TUFRG cross-channel projection operators $\mathbb X$ are linear, the
contributions can be split to arrive at the diagrammatic content of the charge
fluctuations as
\begin{equation}
  V^{\mathrm{ch}} =
  \!\!\!\!\!\! \sum_{\mathcal X\in\{\mathcal P,\mathcal C,\mathcal D\}} \!\!\!\!\!\!
    V^{\mathrm{ch}[\mathcal X]} =
  \!\!\!\!\!\! \sum_{\mathcal X\in\{\mathcal P,\mathcal C,\mathcal D\}} \!\!\!\!\!\!
    \big( 2V^\mathcal{D[X]} - V^\mathcal{C[X]} \big) \,.
\end{equation}
For each originating channel $\mathcal X$, we then report
\begin{equation}
  P_\mathrm{FE}(\mathcal X) = \frac13\Tr\big[
    M_\mathrm{FE}\big(V^{\mathrm{ch}[\mathcal X]}\big) \big] \,,
\end{equation}
which quantifies the magnetic ($\mathcal X=\mathcal C$) and pairing ($\mathcal
X=\mathcal P$) contributions to FE fluctuations. Positive values counteract the
phonon-mediated attraction in the FE sector, i.e., they screen the FE tendency;
negative values reinforce it. \Cref{fig:flow} summarizes the resulting flow.
Panel~(a) shows the absolute value of the leading eigenvalues in the pairing,
magnetic, and charge channels together with the largest element of the
non-phonon-representable vertex $V^{\Lambda,\perp}$, see \cref{eq:split}
and \cref{app:frg-details}. Panel~(b) shows the
non-RPA contributions $P_\mathrm{FE}(\mathcal X)$, resolved by their origin
channel $\mathcal X$. The two kinetic electronic energy scales are indicated by
shading, with the overall bandwidth $W$ in dark gray ($\Lambda>W$) and the gap
$\Delta$ in light gray ($\Delta<\Lambda<W$).

For RG scales $\Lambda$ above the bandwidth $W$, neither the leading channel
eigenvalues [\cref{fig:flow}(a)] nor the FE projections [\cref{fig:flow}(b)]
deviate appreciably from their values for the bare interaction. Only for
$\Lambda$ below $W$ do the electronic fluctuations start to develop nonzero
weight in the FE sector. Between $W$ and $\Delta$, the pairing channel repels FE
fluctuations almost as strongly as the magnetic channel attracts them,
so that the two approximately cancel. For $\Lambda < \Delta$, the magnetic contribution
changes sign and becomes strongly repulsive, such that both pair and spin
fluctuations screen the FE mode. The charge contributions beyond RPA remain
negligible at all scales.

The sign change of the magnetic contribution [\cref{fig:flow}(b)] coincides with
the onset of vertex elements that cannot be represented by the phonon-mediated
interaction: $\max|V^{\Lambda,\perp}|$ [dashed line in \cref{fig:flow}(a)] rises
to an appreciable value at the gap edge $\Delta$ and saturates inside the gap,
an order of magnitude below the leading charge-channel eigenvalue, which itself
remains finite down to $\Lambda\to0$. The renormalization of the $\mathcal D$
channel is thus captured well by the phonon self-energy $\Pi^\Lambda$, and the
absence of the FE instability is a statement about the phonons rather than an
artifact of the decomposition \cref{eq:split}. The quantum paraelectric state
therefore results from virtual pair and spin fluctuations that counteract the
phonon-mediated attraction in the FE sector. In the pairing channel, these are
repulsive across all RG scales $\Lambda$. Resolving the character of the
susceptibility involved in the source ($\mathcal P$) diagram, we find that the
FE repulsion stems mostly from intraband processes [cf.~\cref{fig:flow}(b)],
i.e., processes on one side of the gap. This is as expected for the
particle--particle loop. Interestingly, the FE repulsion in the magnetic
($\mathcal C$) channel also stems from intraband processes, despite being
enabled by a particle--hole loop in the corresponding diagrams. In
\cref{fig:flow}(b), we observe that its sign changes as a function
of $\Lambda$, since the bare intraband particle--hole loop has to integrate to
zero for $\Lambda\to0$. The vertices, however, change with $\Lambda$, so
the magnetic channel weights the fluctuations at different scales nonuniformly,
resulting in a net repulsion.

\section{Conclusion \& Outlook}%
\label{sec:conclusions}
Using the \emph{ab initio} EPFRG, we have shown how electronic correlations help
stabilize the quantum paraelectric state of \ch{SrTiO3}. The EPFRG flow recovers
the \AFD instability at $R$ and remains stable down to $\Lambda=0$ upon damping
of the \AFD modes. Conventional RPA phonon renormalization, on the other hand,
predicts an FE instability. Below the bandwidth, pair and spin fluctuations
largely cancel in the FE sector. Inside the gap, both screen the phonon-mediated
attraction of the FE mode. This interpretation implies that the DFT (PBE) gap, which
underestimates the experimental one, could have a quantitative influence. A
larger gap prolongs the regime in which the two contributions cancel and weakens
intraband processes (which scale with $1/\Delta$). This suggests weaker
screening, i.e., polar modes that are renormalized closer to zero frequency. The
flow moreover already generates the onset of the LO--TO splitting, visible as
the strong dispersion of one polar branch away from $\Gamma$
[\cref{fig:flowph}(d)], although the non-analytic Fröhlich coupling is not
included.

The present approach also offers a route to describing superconductivity in
electron-doped \ch{SrTiO3}~\cite{schooley1964superconductivity, lin2014critical,
collignon2019metallicity}. In the dilute regime, the Fermi level lies only a few
tens of meV inside the $t_{2g}$ conduction band. Adding these carriers directly
to a conventional RPA treatment of the phonon self-energy reintroduces the FE
instability, and the full twelve-band (24-band with spin--orbit coupling) EPFRG
is very costly for such small Fermi surfaces. The constrained FRG
(cFRG)~\cite{honerkamp2012effective, kinza2015lowenergy,
honerkamp2018limitations} instead integrates out all fluctuations that involve
at least one \ch{O}-$2p$ propagator---yielding an effective $t_{2g}$ model that
contains renormalized phonons with the quantum paraelectric stabilization found
here. Not only do the phonons remain stable, but the residual electronic
interaction includes the pairing and magnetic channels (unlike cRPA) and does
not double count the phonon-mediated part. With such a cFRG setup, the
low-energy fluctuations of the doped carriers are then left to subsequent
treatment. Because the Fermi energy is smaller than the relevant phonon
energies, Migdal's theorem does not apply to the doped
carriers~\cite{gorkov2016phonon, gastiasoro2020superconductivity}, and vertex
corrections to the electron--phonon coupling cannot be neglected. The effective
model must also include spin--orbit coupling, which shapes the conduction-band
pockets and enables the linear coupling of the polar
modes~\cite{kozii2019superconductivity, yu2022theory,
gastiasoro2023generalized}. Combined with a treatment of the pairing that does
not rely on Migdal's theorem, such cFRG-generated interactions provide an
\emph{ab initio} framework for weighing the competing pairing scenarios in
dilute \ch{SrTiO3} on equal footing.

\begin{acknowledgments}%
  This research was funded by the Deutsche Forschungsgemeinschaft (DFG; German
  Research Foundation) through SFB 1170 (Project-ID 258499086) and the
  Würzburg-Dresden Cluster of Excellence on Complexity, Topology, and Dynamics
  in Quantum Materials (ctd.qmat; Project-ID 390858490, EXC 2147). The author
  gratefully acknowledges the computing time made available to him on the
  high-performance computer Otus at the NHR Center Paderborn Center for Parallel
  Computing (PC2). This center is jointly supported by the Federal Ministry of
  Research, Technology and Space and the state governments participating in the
  National High-Performance Computing (NHR) joint funding program
  (\url{www.nhr-verein.de/en/our-partners}). The author used Claude Opus 5.5
  (Anthropic) for plotting, data curation, and light edits of the manuscript's
  text.
\end{acknowledgments}

\appendix
% Change cleveref names for appendix sections
\crefalias{section}{appendix}
\crefalias{subsection}{appendix}
\crefalias{subsubsection}{appendix}

\section{Numerical details}
\label{app:numerics}

\subsection{Ab initio calculations}
\label{app:abinitio}
All density functional (perturbation) theory calculations are carried out using
\textsc{Quantum ESPRESSO}~\cite{Giannozzi2009,Giannozzi2017}. For the
transformation of the electronic energies and electron--phonon couplings to the
Wannier basis, we use \textsc{Wannier90}~\cite{Mostofi2014} and the \textsc{EPW}
code~\cite{Noffsinger2010,Ponce2016,lee2023electron}. We apply the
Perdew--Burke--Ernzerhof (PBE) functional~\cite{Perdew1996} with ultrasoft
pseudopotentials~\cite{Vanderbilt1990} from the SSSP
library~\cite{Prandini2018,Prandini2021}, a lattice constant of $a=3.936$\,\AA,
a wave-function (charge density) cutoff of $80\,\mathrm{Ry}$
($400\,\mathrm{Ry}$), and $8\times8\times8$ ($2\times2\times2$) points for the
$\bv k$ ($\bv q$) mesh.

\subsubsection{Wannierization}
The \ch{O}-$2p$ and \ch{Ti}-$t_{2g}$ Wannier functions are obtained by an orthogonal
subspace Wannierization: the two manifolds are disentangled from two disjoint
outer energy windows in a single \textsc{Wannier90} run, such that the two
subspaces are orthogonal at every $\bv k$ point.\footnote{%
  This required patching the \textsc{Wannier90} source in its old 3.x version,
  because EPW is currently fixed to that version.
} Starting from \ch{O}-$p$ and
\ch{Ti}-$d_{xy}$, $d_{yz}$, $d_{xz}$ projections, the nine valence-band
(\ch{O}-$2p$) Wannier functions are disentangled below and the three
conduction-band (\ch{Ti}-$t_{2g}$) Wannier functions above
$10.7\,\mathrm{eV}$, with frozen windows $5.0$--$10.7\,\mathrm{eV}$ and
$10.7$--$13.65\,\mathrm{eV}$, respectively. The valence- and conduction-band
sectors are thus orthogonal in the resulting Wannier basis, and the
tight-binding Hamiltonian matrix is block diagonal; the $p$--$d$
hybridization is entirely contained in the shape of the Wannier functions.
All hoppings, couplings, and interactions are symmetrized under the full cubic
point group $O_h$ (48 operations), which we also use to reduce all
momentum-dependent objects to the irreducible wedge of the Brillouin zone.

\subsubsection{Phonons and EPC}
EPC matrix elements below $10^{-3}$ are dropped, and the acoustic sum rule
(ASR) is enforced on both the force constants and the couplings, using the
corresponding routines provided by the \textsc{divERGe}
library~\cite{profe2024diverge, profe2024codebase}.

\subsubsection{Unscreening}
We obtain $\chi^0$ in \cref{eq:unscr} by integrating the direct particle--hole
($\mathcal D$) channel loop over the full RG flow with a vanishing vertex, on a $16^3$ mesh at
$\mu=10.5\,\mathrm{eV}$ [the same chemical potential used for the FRG
simulations, consistent with the zero line in \cref{fig:model}(a)]. Note that
replacing a Lindhard formulation by the integrated bare FRG susceptibility
($\int\mathrm{d}\Lambda\dot\chi^0$) makes $\chi^0$---and the associated
unscreening---internally consistent. The resulting $\Pi_\mathrm{unscr}(\bv q)$
is Fourier transformed to real space (distances below $4.01\,a$, elements above
$10^{-3}$ of the maximum), symmetrized under $O_h$, and added to the DFPT force
constants, followed by the ASR.

\subsection{cRPA}
\label{app:crpa}
The electron--electron interactions are calculated within the
cRPA~\cite{aryasetiawan2004frequencydependent} using
\textsc{RESPACK}~\cite{nakamura2021respack}, interfaced to
\textsc{Quantum ESPRESSO} and \textsc{Wannier90} via
\textsc{wan2respack}~\cite{kurita2023interface}. The underlying
\textsc{Quantum ESPRESSO} calculations use the PBE functional and the same
pseudopotentials and lattice constant as above, with a wave-function (charge
density) cutoff of $80\,\mathrm{Ry}$ ($400\,\mathrm{Ry}$), and an
$8\times8\times8$ $\bv k$ mesh for both the self-consistent and the
non-self-consistent run. The target space is spanned by the twelve
orthogonal-subspace Wannier functions described above. All polarization
processes within this target space are excluded from the screening (constrained
RPA), such that the resulting interactions can be used in the EPFRG without
double counting. We evaluate the polarization function with a plane-wave cutoff
of $1\,\mathrm{Ry}$ and retain only its static ($\omega=0$) component. From the
screened direct (Coulomb) and exchange integrals, we keep the local (same-site)
matrix elements, i.e., the intra-orbital $U$ and inter-orbital $U'$
density--density interactions as well as the inter-orbital exchange $J$, which
enters both as Hund's coupling and as pair hopping. Intersite interactions are
discarded. The interaction tensor is symmetrized under $O_h$, dropping elements
below $10^{-3}$ of the maximum.

\subsection{EPFRG}
\label{app:frg-details}
We employ the open-source \textsc{divERGe} library~\cite{profe2024diverge,
profe2024codebase} with the TUFRG phonon backend (development branch, see
Ref.~\cite{baum2026electron} for details). The TU form factors include all bonds
up to $1.01\,a$. We start the flow at $\Lambda^\infty=1000\,\mathrm{eV}$ with
the bare (cRPA) vertex. The phonon-mediated interaction \cref{eq:ep-vertex} is
added at bosonic frequency $\nu=0$ for the $\mathcal D$ projection and at
$\nu=\Lambda$ for the $\mathcal C$ and $\mathcal P$ projections. The electronic
self-energy is neglected throughout.

The instabilities are determined by diagonalizing the \emph{physical channels},
i.e., charge ($2V^\mathcal{D}-V^\mathcal{C}$), magnetic ($-V^\mathcal{C}$), and
superconducting ($V^\mathcal{P}$) at every transfer momentum $\bv q$, finding
the overall leading eigenvalue, and inspecting the corresponding eigenvector(s)
for their form factor content. In the RPA ($\mathcal D$ channel only) runs, the
charge channel is $2V^\mathcal{D}$ for consistency. The flow is integrated with
an adaptive Euler scheme,
\begin{equation}
  |\mathrm d\Lambda| = \max\Big[\min\big(0.01\,\Lambda,\;
  80\,\Lambda/\mathcal X_\mathrm{max}\big),\; 10^{-6}\,\mathrm{eV}\Big] \,,
\end{equation}
with $\mathcal X_\mathrm{max}$ the leading channel eigenvalue (in eV). The flow
is stopped when (i)~$\Lambda<10^{-6}\,\mathrm{eV}$, (ii)~$\mathcal
X_\mathrm{max}>80\,\mathrm{eV}$ (for $\Lambda\le3\,\mathrm{eV}$), or
(iii)~$\mathcal X_\mathrm{max}\ge10^4\,\mathrm{eV}$. The leading channel
eigenvalues shown in \cref{fig:flow}(a) are obtained from the vertex without the
bare phonon-mediated interaction $V^\mathrm{ph}$, such that they monitor the
purely electronic and the phonon-renormalized contributions. The FE projections
in \cref{fig:flow}(b), in contrast, include the full phonon-mediated vertex: the
projection \cref{eq:pfe-m} measures the response in the subspace spanned by
$V^\mathrm{ph}$ and would be meaningless without it.

\subsection{Phonon self-energy}
\label{app:pi}
For the dispersions, we
% take the Hermitian part of $\Pi_\Lambda$ that corresponds to real
% force constants and
restore the ASR in $C^\Lambda=C+\Pi^\Lambda$ [\cref{eq:dyson}] by subtracting the induced
self-forces from the on-site blocks. $\Pi^\Lambda$ is unfolded from the
irreducible wedge, Fourier transformed to real space (distances below
$5.01\,a$, elements above $10^{-5}$ of the maximum), resymmetrized, and
interpolated onto a $64^3$ mesh, on which $C^\Lambda$ is diagonalized
along the high-symmetry path. Beyond the last computed step $\ell$, we continue
the self-energy linearly, $\Pi=\Pi_{\ell}+x(\Pi_{\ell}-\Pi_{\ell-1})$,
increasing $x$ until one mode becomes imaginary.

\section{Symmetry obstruction for the \texorpdfstring{\AFD}{AFD} projector}
\label{app:symmetry}
Here we demonstrate that no damping operator of the \AFD modes can
simultaneously be a projector ($P^2=P$), continuous in $\bv q$, and symmetric,
i.e.,
\begin{align}
  P(S\bv q) = \Gamma(S,\bv q)\,P(\bv q)\,\Gamma^\dagger(S,\bv q) \,,
  \label{eq:covariance}
\end{align}
for all operations $S$ of the space group $Pm\bar3m$, with $\Gamma(S,\bv q)$
their action on the 15 mass-weighted displacements (phonon basis).

A continuous, symmetric projector of rank $N$ selects $N$ phonon bands.
Equivalently, these bands can be built from $N$ localized displacement patterns
that are mapped onto each other by the symmetry operations, analogous to
symmetric Wannier functions of electrons. The theory of band
representations~\cite{bradlyn2017topological, cano2018building,
elcoro2017double} classifies all such sets by the site on which the patterns are
centered and by how they transform under the symmetries of that site. Each set
fixes the symmetry labels (irreducible representations) of its $N$ bands at all
high-symmetry momenta. A group of phonon branches can therefore only be cut out
smoothly if the phonons provide exactly these labels.

With the origin on \ch{Sr}, the \AFD triplet at $R$ carries the label $T_{2u}$
(equivalently $R_{25}$, the familiar label of the octahedral tilt for the origin
on \ch{Ti}~\cite{howard1998grouptheoretical}). Only four three-band sets contain
$T_{2u}$ at $R$. The most natural one is the rigid rotation of a \ch{TiO6}
octahedron about its center, i.e., exactly the patterns $\tau_n$ of
\cref{eq:afd-projector}. It fails at $\bv q=\Gamma$: neighboring octahedra share
an \ch{O} atom, so it is impossible that all octahedra rotate in the same sense,
and $\tau_n(\Gamma)=0$. The other three sets require labels at $\Gamma$, $X$, or
$M$ that do not occur in the phonon spectrum (at $\Gamma$, e.g., the phonons
carry only $4T_{1u}+T_{2u}$). An exhaustive check of all three-dimensional label
combinations against the compatibility relations, which connect the labels along
the high-symmetry lines, rules out any other three-band solution as well. The
smallest symmetric set containing the \AFD modes consists of the six \ch{O}
displacements transverse to the \ch{Ti}--\ch{O} bonds, which also contains hard
polar modes that should not be damped.

The consequence for $P_\AFD$ follows by contradiction.
Let $P(\bv q)$ be any continuous, symmetric operator with $0\le P\le1$ that
selects the \AFD triplet at $R$. If $1/2$ were never an eigenvalue of
$P(\bv q)$, keeping only the eigenvectors with eigenvalues above $1/2$,
$Q(\bv q)=\theta\big(P(\bv q)-1/2\big)$, would yield a continuous,
symmetric projector of rank three, which does not exist. Hence every such $P$
has an eigenvalue $1/2$ somewhere in the Brillouin zone, where it is
maximally far from a projector ($\|P^2-P\|=1/4$). For $P_\AFD$, this happens
at $X$ and $M$.

\bibliography{references.bib}

\end{document}